\documentclass{article}
\usepackage[utf8]{inputenc}
\usepackage{authblk}
\usepackage{setspace}
\usepackage[margin=1.25in]{geometry}
\usepackage{graphicx}
\graphicspath{ {./figures/} }
\usepackage{subcaption}
\usepackage{amsmath}
\usepackage{booktabs}
\usepackage{lineno}
\usepackage{hyperref}

\usepackage[style=nejm, 
citestyle=numeric-comp,
sorting=none,
backend=bibtex]{biblatex}
\title{Engineered line diffuser for shadow artifacts mitigation in light-sheet fluorescence microscopy}

\author[1 *]{Akshay Kumar}
\author[1]{Manish Kumar}

\affil{Centre for Sensors, Instrumentation and Cyber Physical System Engineering, Indian Institute of Technology Delhi, Hauz Khas, New Delhi, 110016, India}

\affil[*]{akshay.kumar@sense.iitd.ac.in}

\date{}

\begin{document}

\maketitle

\begin{abstract}
Light-sheet fluorescence microscopy (LSFM) uses a selective plane illumination to improve axial resolution and reduce photobleaching during imaging of biological samples. However, the presence of absorbing and scattering centers in biological specimens cause shadow artifacts, which degrade image quality. We propose two new approaches for reducing shadow artifacts in LSFM. One combines a grating with an engineered line diffuser (ELD), while the other uses a pair of ELDs. These approaches produce multiple light-sheets oriented at different angles simultaneously. Only the first approach suffers from speckle, which is easily reduced by scanning the laser beam. Finally, we demonstrate in agar-based fluorescence samples that our methods effectively mitigate shadow artifacts in LSFM. 
\end{abstract}


\section{Introduction}
Thick biological samples in developmental biology require fast three-dimensional (3D) volumetric imaging with efficient optical sectioning \cite{zhangOpticalSectioningMethods2025}. Several techniques, such as confocal microscopy and multiphoton excitation microscopy, meet these requirements. However, light-sheet fluorescence microscopy (LSFM) unites all these capabilities simultaneously with minimal photobleaching \cite{huiskenOpticalSectioningDeep2004,kumarIntegratedOneTwophoton2018,kumarTiltinvariantScannedOblique2019}. LSFM uses plane illumination rather than conventional wide-field illumination. Plane illumination causes less photodamage and photobleaching in biological samples, allowing a gentler and longer microscopic study. Traditionally, LSFM consists of two orthogonal arms: the illumination arm, which creates plane illumination, and the detection arm that detects excited fluorescence \cite{olarteLightsheetMicroscopyTutorial2018}. The detection arm aligns the detection objective lens' working distance with the illumination plane. A selective thin planar illumination from illumination objective reduces the out-of-focus fluorescence excitation, resulting in an excellent optical sectioning.

\begin{figure}[htbp]
\centering
\includegraphics[width=\linewidth]{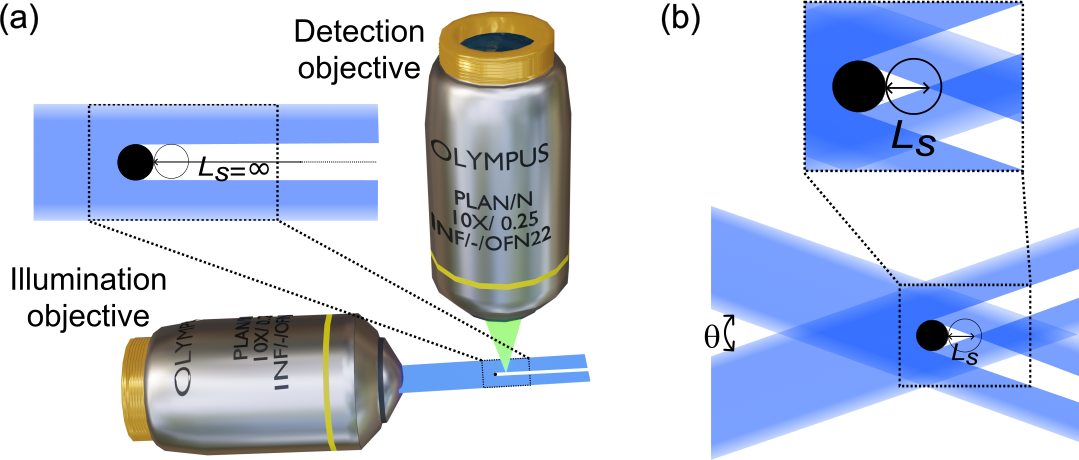}
\caption{(a) Schematic of a light-sheet microscope depicting the formation of shadow artifacts (unidirectional illumination). (b) Schematic showing the reduction of shadow artifacts by introducing angular diversity in illumination. (See supplementary note S1)}
\label{fig1}
\end{figure}

The conventional LSFM suffers from "shadow artifacts" \cite{ricciRemovingStripingArtifacts2022}, which are long streaks of darkness along the illumination direction caused by particles that either scatter or absorb light (see Fig. \ref{fig1}a and supplementary note S1). This prevents the imaging within shadow streaks. These streaks lead to poor images with a lower fluorescence signal-to-background ratio. Thus, it is desirable to remove these shadow artifacts in an LSFM system.

Multiple methods have been implemented to mitigate shadow artifacts. These include self-reconstructing Bessel \cite{planchonRapidThreedimensionalIsotropic2011} and Airy beams\cite{vettenburgLightsheetMicroscopyUsing2014}, multi-directional illumination using two collinear light sheets from opposite sides \cite{huiskenEvenFluorescenceExcitation2007}, pivoted light-sheet scanning via fast scan mirrors or acousto-optic deflectors \cite{huiskenEvenFluorescenceExcitation2007,sancataldoFlexibleMultiBeamLightSheet2019}, diffuse light-sheet microscopy using an actuated diffuser or scanned beam \cite{taylorDiffuseLightsheetMicroscopy2018a}, and microlens-array-based LSFM \cite{ryuStripeArtifactMitigation2025}. These techniques may involve post-processing deconvolution for self-reconstructing beams, additional illumination objectives, or active wide-angle (full FOV) optical scanning  within each exposure. Regardless of their differences, all of these shadow-mitigation methods rely on a common principle of introducing angular diversity (Fig. 1b) into illumination. Except for dual-sided illumination \cite{huiskenEvenFluorescenceExcitation2007} and microlens-array LSFM \cite{ryuStripeArtifactMitigation2025}, all prior methods rely on active beam scanning to achieve angularly diverse, uniform illumination. In this work we present new approaches to perform angularly diverse illumination without a need for an active scan.

Here we introduce two new methods; one uses a combination of an engineered line diffuser (ELD) and a diffraction grating, and another uses two ELDs paired together to create multiple angularly diverse light sheets at the sample plane simultaneously and deterministically. Both our methods generate light-sheet using ELD instead of a conventional cylindrical lens. The ELDs used here are beam-shaping micro-optic elements that transform a laser beam into a uniform line pattern. To demonstrate effectiveness of these methods in reducing shadow artifacts, we image an agar-based sample embedded with micro-glass beads and absorbing emery particles.

\begin{figure}[htbp]
\centering
\includegraphics[width=\linewidth]{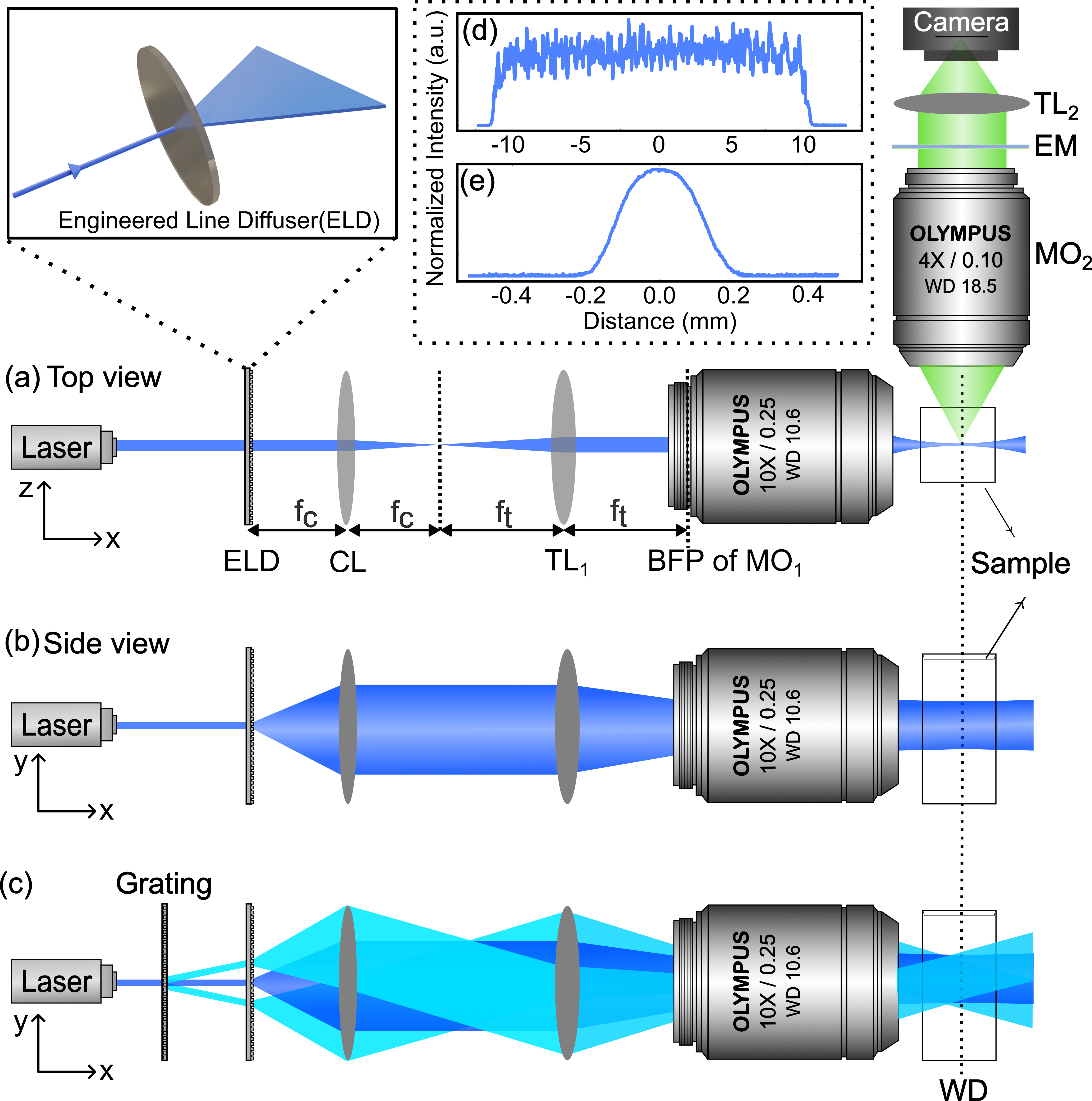}
\caption{Schematics of our LSFM system implemented using an engineered line diffuser (ELD): (a) System top view, schematic of ELD (inset). (b) Side view of illumination arm. (c) Grating-ELD pair-assisted angular diverse light-sheet illumination. Intensity line profile of  (d) output beam from ELD and (e) input Gaussian beam. CL: collimating lens; TL\textsubscript{2}: tube lens; EM: emission filter; WD: working distance.  }
\label{fig2}
\end{figure}

\section{Experimental Setup}
In our LSFM system the ELD enables inherently static, angularly diverse illumination when combined with diffraction grating or another ELD. We used a laser (DPSS, 473 nm, 0-100 mW) with a Gaussian profile in our system for excitation (see Fig. \ref{fig2}a). The unexpanded laser falls on ELD (0.4° x 100° Line Pattern, ED1-L4100, Thorlabs) to create a ray fan with 100° divergence in the XY plane and 0.4° divergence in the XZ plane. Unlike the cylindrical lens, the created line profile is highly symmetric; the edges are nearly as bright as the center, with a sharp drop-off at the boundaries. Further, this ray fan is collected by a collimation lens, CL (f=100 mm, achromatic doublet, AC254-100-A-ML, Thorlabs). The ELD is placed at the back focal plane of the CL that converts the ray fan into an elongated line-like collimated sheet at the front focal plane of the CL. We further demagnified that intermediate enlarged light-sheet using a demagnification optics. The demagnification optics consists of a tube lens TL\textsubscript{1} (f=100 mm, achromatic doublet, AC254-100-A-ML, Thorlabs) and a microscope objective lens MO\textsubscript{1} (PLN 10X, 0.25 NA, Olympus). The TL\textsubscript{1} back focal plane is matched with the front focal plane of the CL, and the TL\textsubscript{1} front focal plane is matched with the back focal plane of the MO\textsubscript{1}, such that CL and TL\textsubscript{1} form a 4-f imaging system. The demagnification optics produces the desirable light-sheet at the working distance of the MO\textsubscript{1}. The sample must be positioned at the MO\textsubscript{1} working distance; accordingly, the light-sheet has to be aligned so that it illuminates the plane centered at the MO\textsubscript{1} working distance, where the light-sheet reaches its minimal thickness. In addition, an orthogonal detection arm relative to the illumination arm captures the emitted fluorescence signal. The detection arm consists of a detection microscope objective, MO\textsubscript{2} (PLN 4X, NA: 0.1, Olympus) followed by  a tube lens TL\textsubscript{2} (AC254-100-A-ML, f=100 mm, achromatic doublet, Thorlabs) and a monochrome CMOS camera (FL3-U3-32S2M-CS, 3.2 MP, FLIR) placed at the back focal plane of the TL\textsubscript{2}. To capture the selective fluorescence signal, we placed a WGFP emission filter ($\lambda_{CWL}$ = 510 nm, MF510-42, Thorlabs) in the infinity space between the detection objective and the TL\textsubscript{2}.

\section{Sample Preparation}
To mimic a biological sample with scattering centers that give rise to the shadow artifacts, we created a transparent sample containing agarose (A6013, Sigma-Aldrich), glass microspheres (size $\le$ 106 $\mu$m, G4649, Sigma-Aldrich), fluorescein sodium salt (46960, Sigma-Aldrich), and distilled water. Agarose (0.5\% w/v) was dissolved in distilled water by continuous heating until clear. Then we mixed glass microspheres (0.01\% w/v) and fluorescein (0.005\% w/v) in the hot agarose solution and stirred to ensure even distribution. The liquid solution was then transferred into a quartz cuvette and allowed to slowly solidify at room temperature ($\sim$25°C). 

\begin{figure}[hbtp]
\centering
\includegraphics[width=\linewidth]{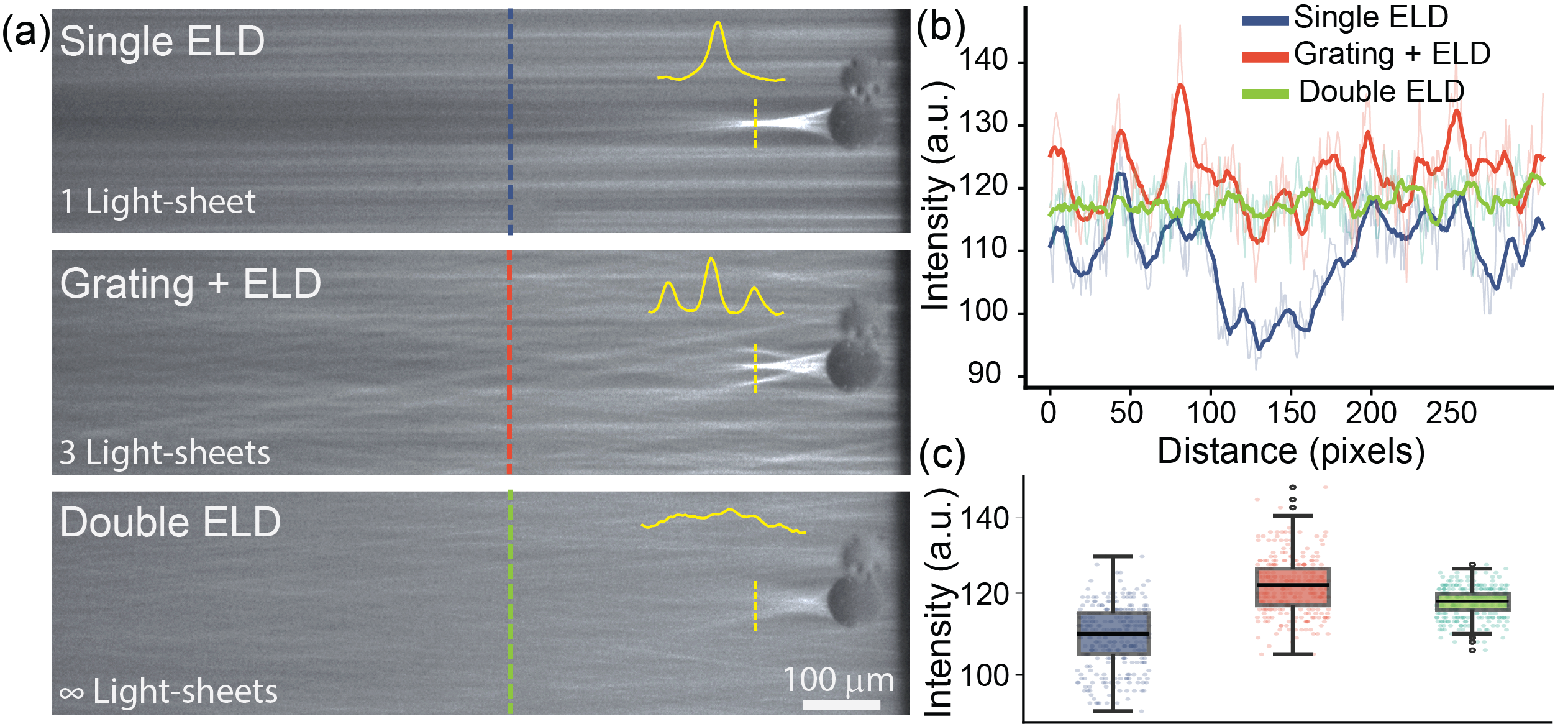}
\caption{Image of fluorescent agar sample embedded with glass microsphere using our LSFM system: (a) experimental images incorporating one light-sheet, three light-sheets, and a continuous spectrum of light-sheets (top to bottom). (b) Intensity line profile along the line in (a): dark lines are moving averaged. (c) intensity distribution along the line shown by the box plot}
\label{fig3}
\end{figure}

\section{Result and Discussion}
We imaged the prepared agar samples to verify our LSFM system. Our sample contains fluorescein dye that fluoresces with our  473 nm laser illumination. Shadow artifacts are clearly seen during the selective plane imaging in our LSFM system (Fig. \ref{fig2}a). The system still provides unidirectional light-sheet illumination, while the glass sphere strongly refracts light, casting shadow artifacts after it (top results in Fig. \ref{fig3}a). In order to introduce angularly diverse light-sheet, we used a diffraction grating (R1L3S14N, 40 lp/mm) before the ELD (Fig. \ref{fig2}c). This results in multiple diffraction spots that are simultaneously incident onto the ELD. These multiple laser spots generate light-sheets at different angles in the sample plane, intersecting at the working distance of MO\textsubscript{1} (Fig. \ref{fig2}c). Our LSFM system uses only three diffraction spots (0, -1, and +1), as shown in Fig. \ref{fig2}c. We don't use higher-order diffraction spots due to the limited NA of our optics. The larger the offset (y) between the first and central diffraction orders, the larger the angle of light-sheet at the sample plane. We had 22 cm separation between the grating and ELD, producing an offset (y) = $\pm 4.16$ mm on the ELD, which sets the angular diversity at the sample plane ($\theta = \pm 13.37^\circ$). Supplementary Notes S3 and S4 and Table S1 detail the relationship between angular diversity ($\theta$) and offset (y). In our second configuration we replaced the diffraction grating with another ELD. This provides a continuous spectrum of angularly diverse light-sheets at the sample plane. The ELD-ELD separation was kept at 15 mm. In this new illumination design, the first ELD is responsible for creating a uniform ray fan that creates a constant intensity line profile on the subsequent ELD. The space beyond the second ELD consists of a continuous spectrum of angularly diverse light-sheets (see Supplementary Fig. S2). We therefore have three illumination approaches to LSFM: a conventional single ELD for a unidirectional light-sheet \cite{taylorDiffuseLightsheetMicroscopy2018a}, a grating-ELD pair for a discrete number of angularly diverse light-sheets (our first approach), and a double ELD pair with a continuous spectrum of angularly diverse light-sheets (our second approach). 
Next, we image the agar-based glass microsphere samples using the above three LSFM illumination approaches. Across all three configurations, illumination power at the sample stays at 30-35 $\,\mu W$ to maintain comparable fluorescence, while input power ranges from 1 to 8 $mW$. The obtained images are displayed in Fig. \ref{fig3}a. An intensity line plot (see Fig. \ref{fig3}b) along a shadow-prone area shows that the grating-ELD and double ELD illumination systems have weaker shadow artifacts in comparison to the unidirectional light-sheet system. Figure \ref{fig3}c compares the spatial intensity spread along the line profile in all three images. Clearly, the double ELD approach provides a high illumination uniformity due to an effective angular diversity. Additionally, we measured light-sheet thickness in all three configurations to characterize axial resolution and optical sectioning (see supplementary note S5).  
\begin{figure}[htbp]
\centering
\includegraphics[width=\linewidth]{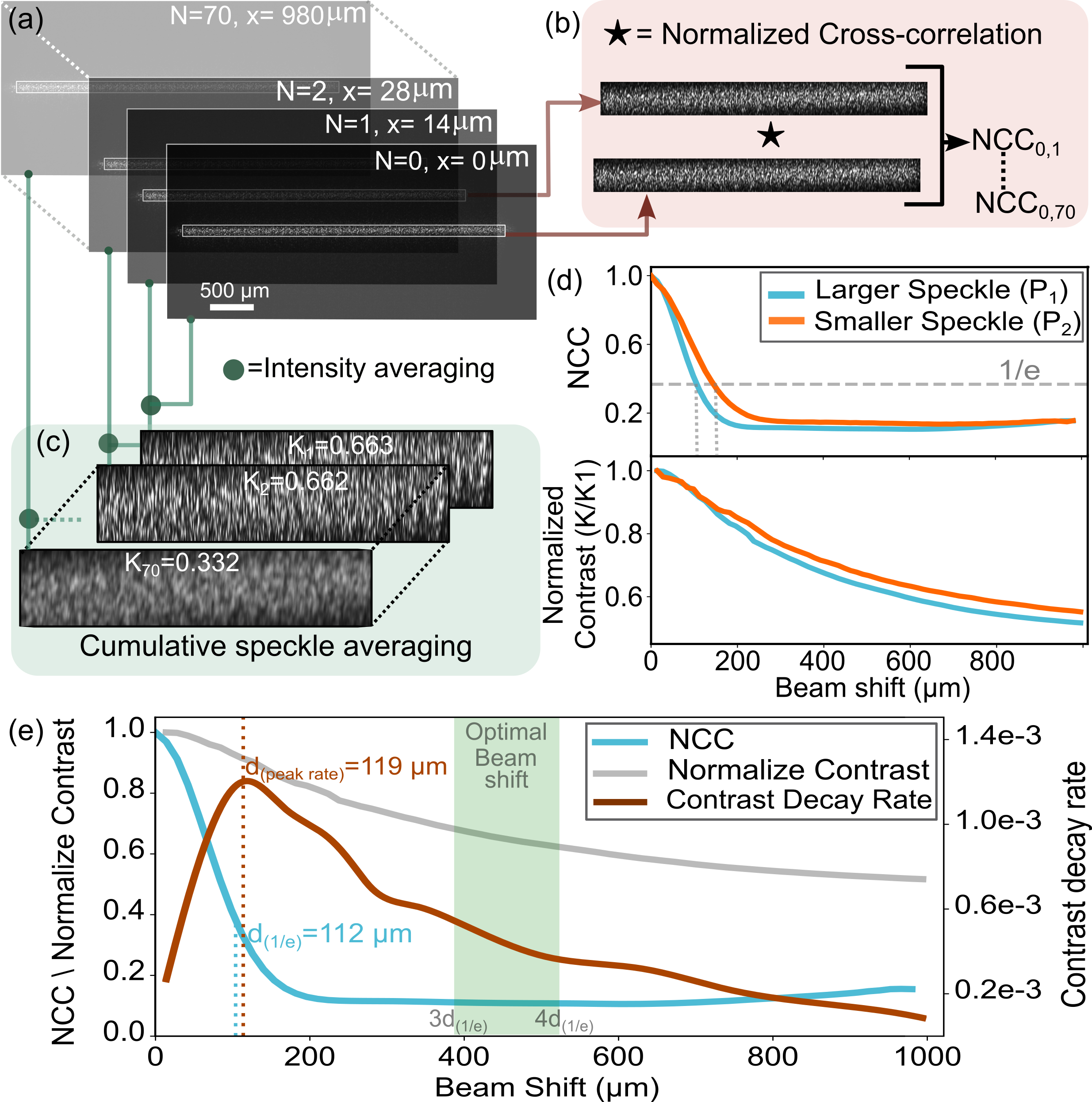}
\caption{(a) Image sequence showing speckle in light-sheet cross-section view at the working distance of illumination objective. (b) Image processing showing NCC performed on every frame w.r.t. the first frame. (c) Calculation of cumulative intensity average of captured frames and their speckle contrast ($K$). (d) plot of NCC and normalized speckle contrast w.r.t. beam shift for two different speckle sizes, and (e) plot of speckle contrast decay rate vs beam shift for.}
\label{fig4}
\end{figure}

\subsection{Speckle reduction}
Our grating-ELD assisted LSFM system mitigates shadow artifacts, but images still show granular elongated patterns along the light-sheet propagation direction. These undesirable patterns are too fine to be caused by the glass beads or other physical centers. These patterns occur due to laser speckle \cite{daintyLaserSpeckleRelated1975}, which results from the scattering at the ELD surface. These speckle patterns can be reduced by standard speckle reduction approaches \cite{daintyLaserSpeckleRelated1975}. In our double ELD illumination approach, the speckle sizes are so small (< 2 px) that they do not get resolved. This results in cleaner, uniform background images. On the other hand, in the ELD-grating pair enabled LSFM configuration, the speckle are larger in size, making them visible. Hence, the ELD-grating illumination approach requires additional method for speckle reduction. We select the popular speckle averaging approach \cite{akramLaserSpeckleReduction2010} using a galvo scanner assisted laser scanning.

To determine how far speckle patterns should sweep during a single frame exposure time for an effective contrast reduction, we directly imaged the light-sheet onto the camera sensor positioned at the illumination objective’s working distance. Capturing the cross-sectional intensity profile of the light-sheet enables us to determine the spatial distribution of the speckle. Subsequently, we captured multiple frames by a galvo-scanner assisted shifting of the laser beam across the ELD (see supplementary Fig. S5). Between two frames, the laser beam shifts horizontally by a distance $14 \mu m$ on the ELD. We analyzed the speckle patterns by calculating the normalized cross-correlation $
\text{NCC} = \frac{\sum_{x,y} \left[ I_0 - {\langle I_0\rangle} \right] \left[ I_n - {\langle I_n \rangle} \right]}{\sqrt{\sum_{x,y} \left[ I_0 - {\langle I_0 \rangle} \right]^2 \sum_{x,y} \left[ I_n - {\langle I_n \rangle} \right]^2}}
$ of each $n^{th}$ frame relative to the $0^{th}$ frame (Fig. \ref{fig4}b). Following this, each frame went through a cumulative intensity averaging to mimic the the camera exposure (Fig. \ref{fig4}c). The speckle contrast (\(K = \frac{\sigma}{\langle I \rangle}\), where $\sigma$ = standard deviation and $\langle I \rangle$ = mean intensity) was calculated after each frame during the cumulative averaging process. In Figure \ref{fig4}d, the NCC and speckle contrast were plotted against the beam shift (in $\mu m$) on the ELD for two speckle sizes, $P_1$ and $P_2$, where $P_1 > P_2$. Speckle sizes were modulated by changing the incident laser beam size on the ELD. We used a beam expander to enlarge the beam; a larger beam width produces smaller speckle and vice versa (see supplementary Table S4). For larger speckle ($P_1$), the NCC declines more rapidly to the baseline levels. We define a  \textit{decorrelation beam-shift} ($d_{1/e}$) parameter as the shift distance over which NCC reaches $1/e$ times the maxima. This $1/e$ value follows from a similar definition of \textit{decoherence length} \cite{goodmanSpecklePhenomenaOptics2007}. We observe that speckle contrast follows a similar reduction in its value that reaches a baseline. A reduction in speckle contrast enhances the SNR in fluorescence images.

\begin{figure}[htbp]
\centering
\includegraphics[width=\linewidth]{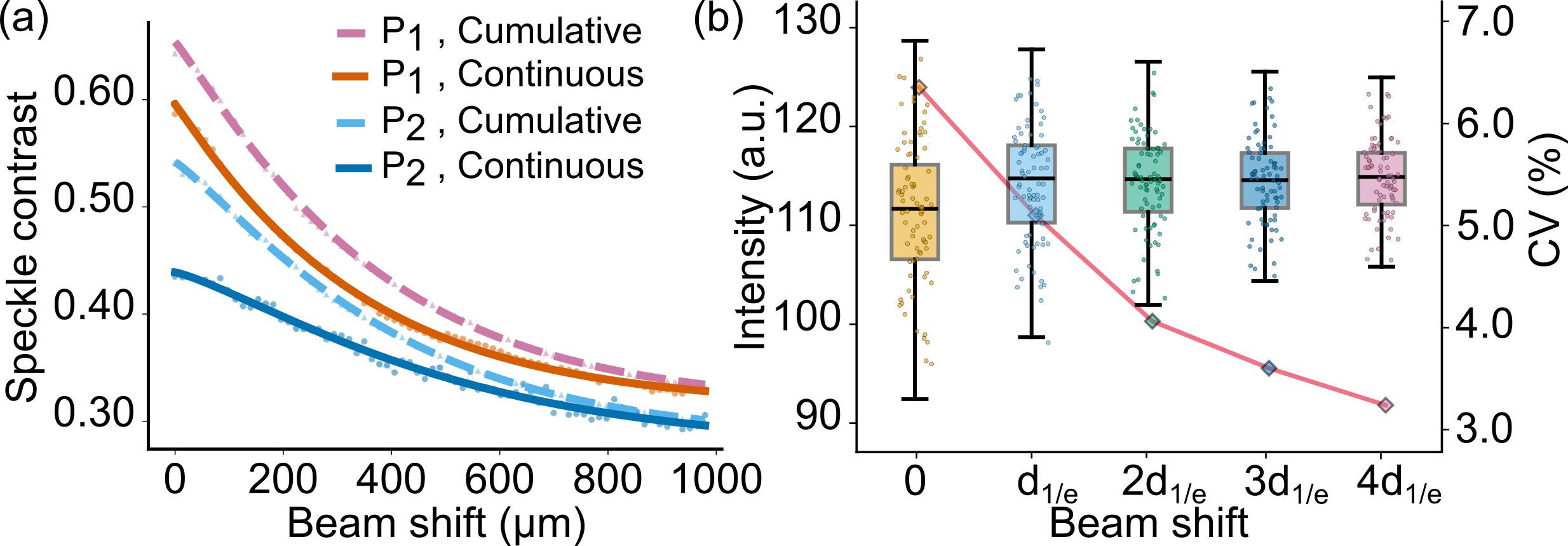}
\caption{(a) Comparison of speckle contrast calculated by manual intensity averaging and camera exposure averaging w.r.t. beam shift. (b) Intensity (left axis) box plot for speckle reduction w.r.t. beam shift in agar-based sample without shadow centers and line plot for coefficient of variation (right axis). 
}
\label{fig5}
\end{figure}

 To further analyze our plots, we computed the contrast decay rate as a function of beam shift (Fig. \ref{fig4}e). When NCC is plotted alongside the contrast decay rate, we see that the peak decay rate occurs at $\sim119 \mu m$ beam shift, which closely matches the \textit{decorrelation beam-shift} at $\sim112 \mu m$. This agreement suggests that, prior to decorrelation, the contrast decay rate increases as distinct speckle patterns emerge, and increasing beam shift effectively decreases contrast. However, after decorrelation, the contrast decay rate decreases because statistical averaging (\(1/\sqrt{N}\)) becomes dominant (see supplementary Fig. S6). After longer beam shift, decorrelation becomes irrelevant in decreasing overall contrast, leading to a decrease in the decay rate. Therefore, the key threshold for efficient speckle suppression is the \textit{decorrelation beam-shift}. The beam should be shifted by approximately 3-4 times the \textit{decorrelation beam-shift}; beyond this point, the contrast decay rate becomes low, and further shifting becomes ineffective. This optimal scanning range is illustrated in Fig. \ref{fig4}e. To verify that speckle contrast behaves similarly during the real camera exposure, we performed another experiment by capturing a continuous exposure image while the beam was moving on the ELD. A speckle contrast pattern is shown in Fig. \ref{fig5}a for both cumulative frame averaging and continuous exposure in the camera. Moreover, to verify how much speckle reduction translates to a uniform light-sheet, we capture images of fluorescein-infused agar sample without any shadow centers. Images were taken with a linear ramp-like beam oscillation distance as a multiple of speckle \textit{decorrelation beam-shift} ($d_{1/e}$). In Fig. \ref{fig5}b, the coefficient of variation (\(\text{CV} = \frac{\sigma}{\langle I \rangle} \times 100\%\)) is plotted against intensity values for the 10 px column in the middle of those images. That shows a significant reduction in intensity fluctuation due to speckle.

\begin{figure}[htbp]
\centering
\includegraphics[width=\linewidth]{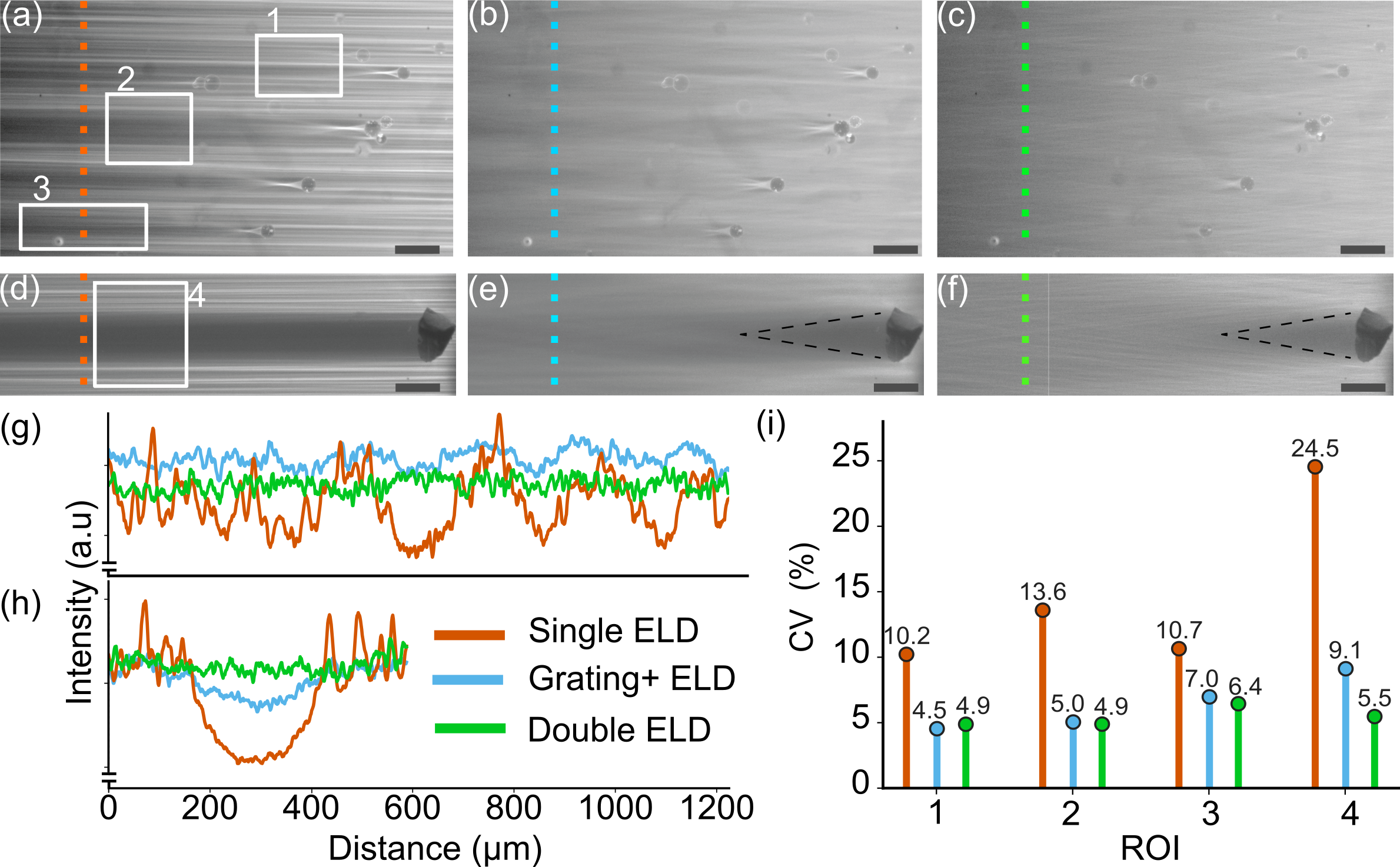}
\caption{ Image of fluorescent agar sample using our LSFM system. (a)-(c) Embedded glass microspheres. (d)-(f) Embedded emery particles. (a) \& (d) for single ELD, (b) \& (e) for grating + ELD with speckle reduction scanning, and (c) \& (f) for double ELD illumination setup. (g) Intensity line profile for (a)-(c), (h) for (d)-(f). (i) Coefficient of variation for the corresponding regions 1-4 in all three setups. (Scale bar: 200$\mu m$).}
\label{fig6}
\end{figure}

Finally, we evaluate our LSFM system using the speckle reduction method. We investigate shadow reduction in two types of shadow centers: small glass microspheres ($\sim 60 \,\mu m$) as scattering or highly refracting shadow centers and larger emery particles ($\sim 200 \,\mu m$) as absorbing shadow centers. Fig. \ref{fig6} shows the final results of both types of samples with three approaches: (1) single ELD, (2) grating-ELD pair with speckle reduction scan distance of 3$d_{1/e}$, and (3) double ELD pair without any scan. Shadow artifacts and intensity fluctuations are reduced significantly in the last two approaches. Figures \ref{fig6}g-\ref{fig6}h show the line plots across the dotted lines marked in Figs. \ref{fig6}a-\ref{fig6}f. To assess the uniformity of the LSFM images, we calculated \textit{coefficient of variation} (CV) in four distinct regions of interest (ROI 1-4 marked in Fig. \ref{fig6}a). Figure \ref{fig6}i shows a significant reduction in CV for both of our approaches. The triangular dotted region shown in Fig. \ref{fig6}(e) and \ref{fig6}(f) corresponds to the shadow length that matches the predictions (See Supplementary Table S1).

\section{Conclusion}
In conclusion, we demonstrated two new ELD-assisted LSFM systems that produce angularly diverse light-sheet illumination to mitigate shadow artifacts. The first approach using an ELD-diffuser pair achieved angular diversity with three light-sheet orientations.  A small distance laser scan corresponding to $3d_{1/e}$ or approx. half the laser beam diameter (see Supplementary Table S4) within a camera exposure time is sufficient for and effective speckle reduction. We do this using a small angle scan of a galvo scanner where beam scanning does not affect light-sheet FOV. This decoupling of speckle reduction mechanism from light-sheet FOV extent was not realizable in prior approaches. Our second approach involving double ELDs introduces a continuous angular diversity for shadow mitigation and achieves completely passive, scan-free speckle suppression. Despite their advantages, our methods do have a few limitations. Our first approach provides a smaller beam waist suitable for better optical sectioning  with scanning, while the second approach provides less optical sectioning but with single-shot imaging suitable for fast imaging. In the future, the galvo scanner may be replaced with a low-cost scanning mechanism based on a stepper or servo motor for small oscillation, and a narrower divergence ELD ($0.1^\circ\text{–}0.2^\circ$) will improve double ELD configuration optical sectioning.

\subsection*{Funding}
Anusandhan National Research Foundation (ANRF) (SRG/2022/000930).

\subsection*{Disclosures} The authors have filed a patent related to this work.

\subsection*{Data Availability}
Data underlying the results presented in this paper are not publicly available at this time but may be obtained from the authors upon reasonable request.

\newpage

\section*{Supplementary Materials}

\setcounter{section}{0}
\setcounter{subsection}{0}

\renewcommand{\thesection}{S\arabic{section}}
\renewcommand{\thesubsection}{S\arabic{section}.\arabic{subsection}}

\setcounter{figure}{0}
\setcounter{table}{0}
\setcounter{equation}{0}

\renewcommand{\thefigure}{S\arabic{figure}}
\renewcommand{\thetable}{S\arabic{table}}
\renewcommand{\theequation}{S\arabic{equation}}

\section{Angular diversity and its effect on shadow length}

\begin{figure}[htbp]
\centering
\includegraphics[width=\linewidth]{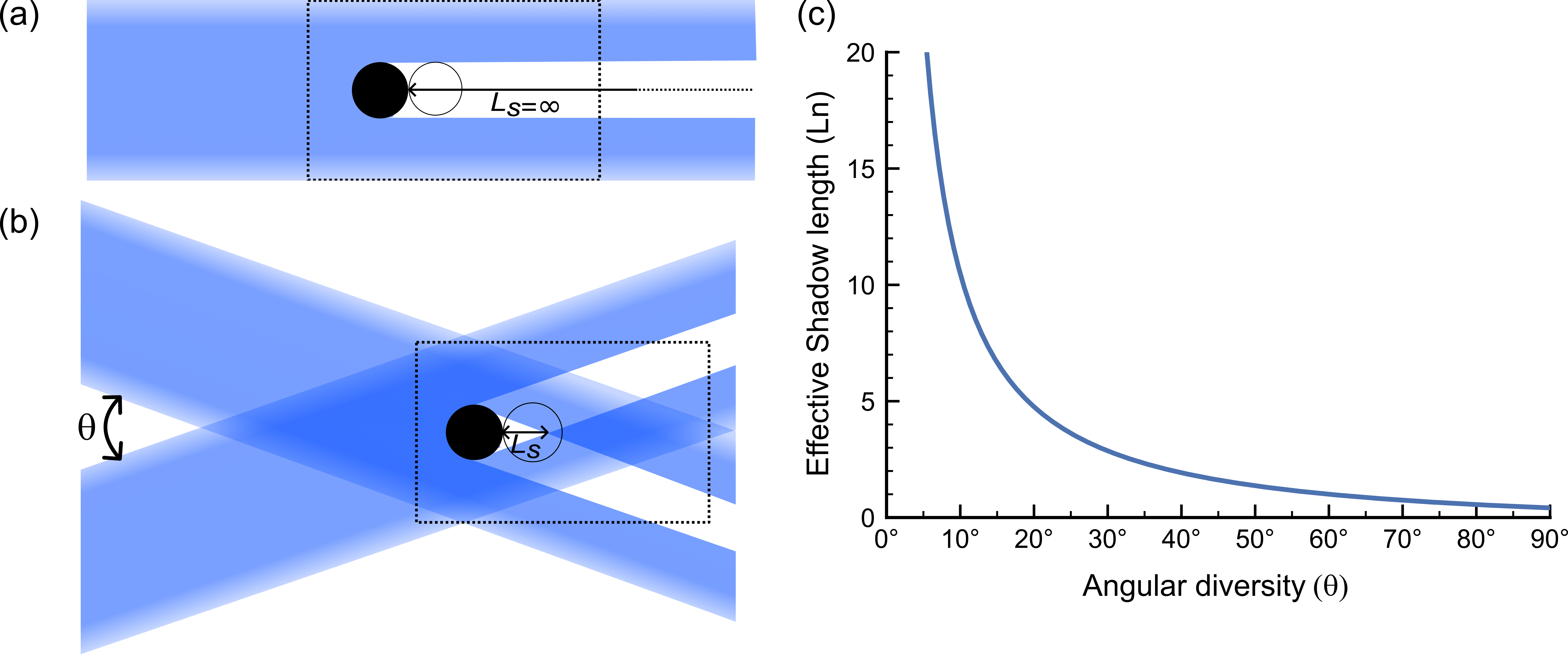}
\caption{Schematic illustrating shadow formation caused by an absorbing particle placed in the path of (a) unidirectional light sheet illumination, (b) angularly diverse illumination, where shadow length is $L_s$, (c) the plot of angular diversity ($\theta$) versus effective shadow length ($L_n$)}
\label{figs1}
\end{figure}

Angularly diverse illumination is an optical technique that uses multiple light sources or a modulated single source to illuminate an object from various angles simultaneously or sequentially. A unidirectional light-sheet illumination will create a shadow with infinite length ($L_s= \infty$) as shown in Supp. Fig.\ref{figs1}(a). While introducing two light-sheet illuminations that make an angle $\theta$, they will form an angularly diverse light sheet illumination as shown in Supp. Fig.\ref{figs1}(b), and shadow length $L_s$ will reduce. $L_s$ will depend on $\theta$ the radius of the absorbing center. Normalizing shadow length with the radius of the absorbing center, we get effective shadow length ($L_n$) which is shadow length ($L_s$) divided by the radius of the absorbing particle (r). 
\begin{equation}
    \text{Effective shadow length} (L_{n})=\frac{Shadow\ length\left(L_{s}\right)} {Radius\ of\ absorbing\ centre (r)}
\end{equation}

Establishing a relation between effective shadow length ($L_n$) and angular diversity ($\theta$) we get that effective shadow length ($L_n$) decreases reciprocally with respect to angular diversity ($\theta$).

\begin{equation}
 L_{n}=\ \frac{L_{s}}{r}=\frac{\left(1-Sin(\theta/2) \right)}{Sin(\theta/2) }   
\end{equation}

\newpage
\begin{figure}[hbp]
\vspace{25pt}
\centering
\fbox{\includegraphics[width=0.98\linewidth]{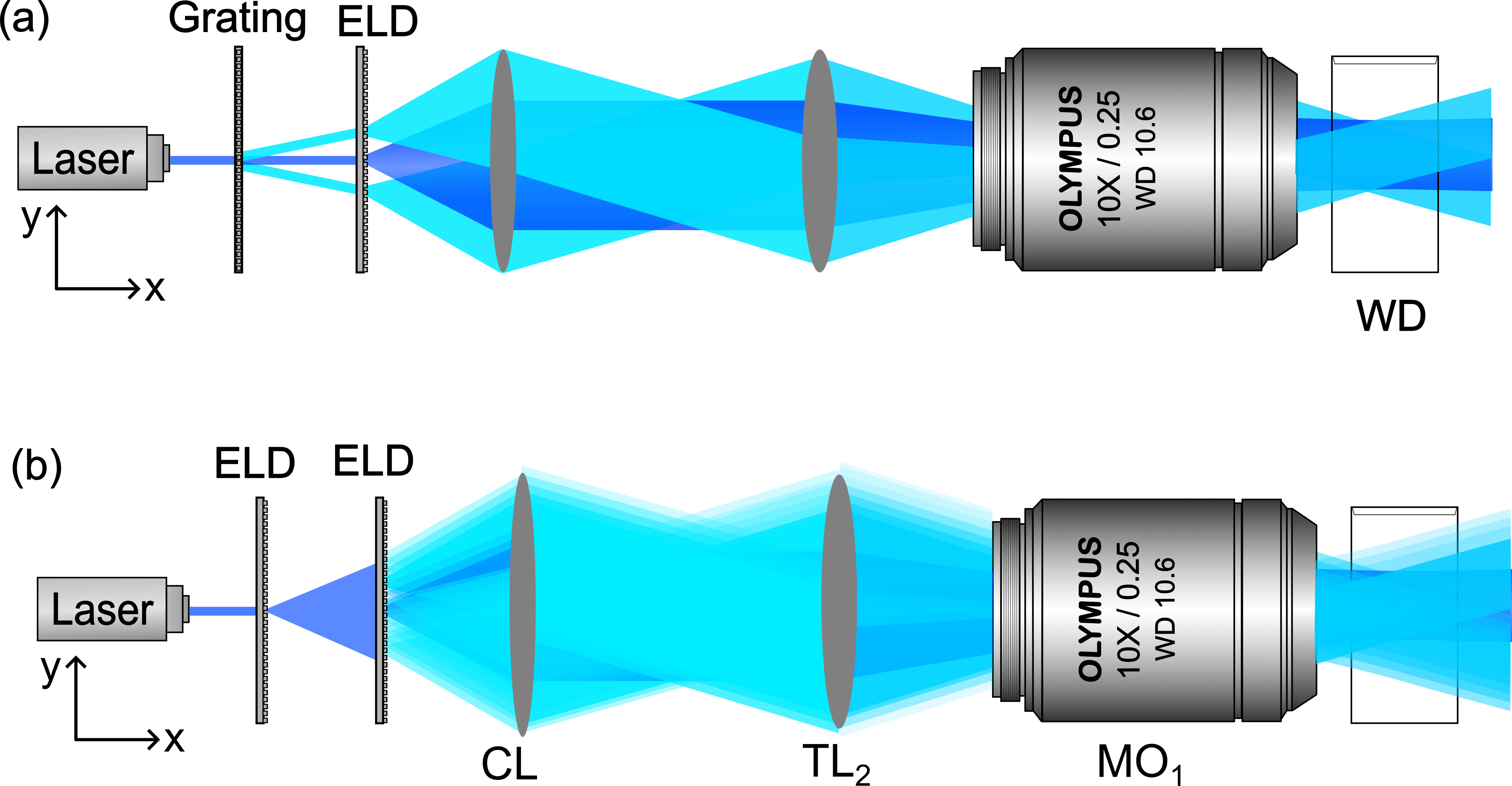}}
\caption{Schematic diagram of our LSFM system illumination arm while using (a) Grating + ELD configuration showing formation of 3 angularly diverse light-sheets, (b) Double ELD configuration showing the formation of a continuous spectrum of angularly diverse ($\infty$)light-sheets }
\label{figs2}
\end{figure}

\section{Field of view calculation (FOV) and Nyquist criteria for detection arm}

\begin{itemize}
    \item Detection objective (MO2)
    \begin{itemize}
        \item Native magnification = 4X
        \item N.A. = 0.1,
        \item Field no. = 22
    \end{itemize}
    \item Tube lens (TL2), focal length = 100 mm
    \item Camera: Flir 3.2 MP monochrome
    \begin{itemize}
        \item Pixel size = 2.5 $\mu m$
        \item  Image dimensions = 1920 X 1080 px
        \item Image space field of view ($FOV_{img}$) = 4.8 X 2.7 mm 
    \end{itemize}
    \item Magnification of the system (M) \[ = \frac{f_{tube}}{f_{obj}}=\ \frac{f_{tube}\ \ast native\ magnification}{f_{native\ tube}} = \frac{100\ast 4X}{180}=2.22X\]
    \item Field of view (FOV) in object space ($FOV_{obj}$)\[ =\frac{{FOV}_{img}}{M}=\frac{4.8\ast 2.7\ mm}{2.22} = 2.181 * 1.227 \ mm\ = 2181 * 1227\ \mu m \]
    
\end{itemize}
We have used less magnification (2.22X) than the native 4X by using a 100 mm tube lens so we can image the maximum native FOV of MO2 on the limited image sensor.

For imaging with our LSFM system, we ensured that the Nyquist sampling criteria is satisfied, such that the highest spatial frequency (resolution of microscope objective) present in the image is sampled by at least two pixels on the camera sensor.

\[\text{Resolution at image plane} \geq 2*\text{pixel size}\]

\[\text{Resolution of } MO_2 \ \text{at object plane} = \frac{0.6.(\lambda= 473nm)}{N.A}= 3.18\ \mu m\]

\[\text{Resolution at image plane = Resolution at object plane} * M = 3.18*2.22\ \mu m= 7.06\ \mu m\]

\[7.06\geq 2*2.5 \ \text{Nyquist criteria satisfied}\]

\section{Angular diversity calculation in our LSFM system}

\begin{figure}[htbp]
\centering
\fbox{\includegraphics[width=0.98\linewidth]{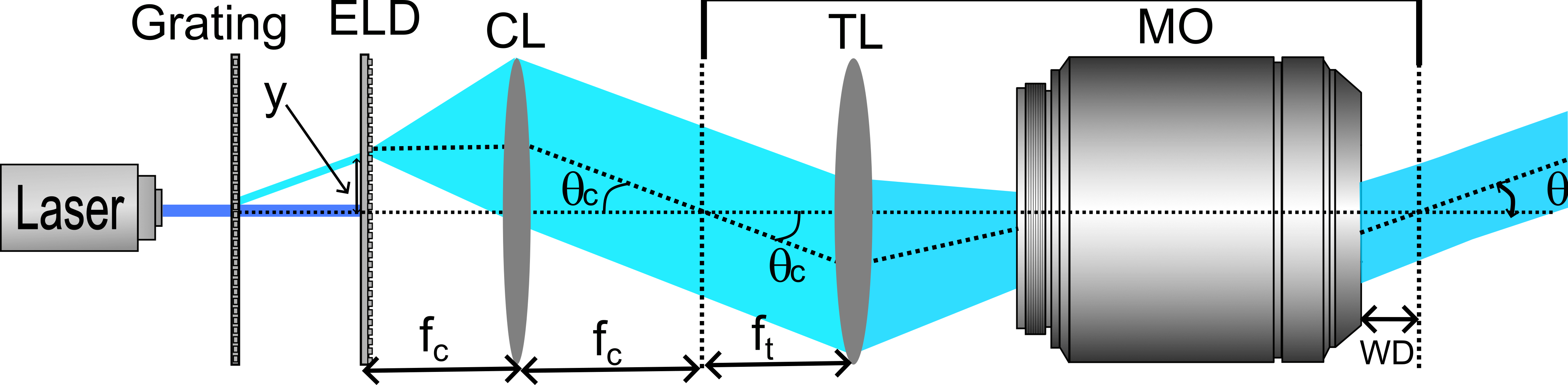}}
\caption{Schematic diagram of the LSFM illumination arm while using the grating+ELD setup showing the formation of the angle of light-sheet at the sample plane}
\label{figs7}
\end{figure}
\begin{itemize}
    \item $\theta_s$= Angular diversity at sample plane   
    \item $\theta_c$= Angular diversity at intermediate plane
    \item y = offset distance from optical axis on ELD
    \item M = Magnification of tube lens and microscope objective system
    \item $f_c$ = focal length of CL
    \item $f_t$ = focal length of TL
\end{itemize}

\[tan\theta_c= \frac{y}{f_c}\]
Magnification of the system (M) \[ = \frac{f_{tube}}{f_{obj}}=\ \frac{f_{tube}\ \ast native\ magnification}{f_{native\ tube}}= \frac{f_{t}\ \ast 10X}{f_{native\ tube}=180 mm}\]

\begin{equation}
    \theta_s = \theta_c \ast M
\end{equation}

\newpage
\section{Experimentally obtained angular diversity}
\label{sec:angular_diversity}

To quantify the angular diversity realized at the sample plane in our LSFM illumination arm (Fig.~S2), we calculate the final angular diversity at the sample and compare it with experimental results.

\subsection{Grating-ELD Configuration}
In the grating—ELD configuration, 
\begin{itemize}
    \item  Ronchi ruling $40~\text{lp/mm}$ grating period $d = 25~\mu\text{m}$ 
    \item grating-ELD distance  $L = 22~\text{cm} =220~\text{mm}$
    \item $\lambda = 473~\text{nm}$
\end{itemize}
Under normal incidence, the first-order ($m = \pm 1$) diffraction angle $\theta_1$ is given by the grating equation:

\[\theta_1 = \arcsin\left(\frac{m\lambda}{d}\right) = \arcsin\left(\frac{0.473~\mu\text{m}}{25~\mu\text{m}}\right) = \pm 1.084^\circ\]

Propagating over $L = 220~\text{mm}$ produces a lateral offset$y$ on the ELD of

\[y = L \tan\theta_1 = 220~\text{mm} \times \tan(1.084^\circ) = \pm 4.16~\text{mm}\]

corresponding to a total separation of $2y = 8.32~\text{mm}$ between the $+1$ and $-1$ orders.

The collimating lens CL ($f_c = 100~\text{mm}$) converts this offset into an intermediate half-angle $\theta_c$:
\[
\tan\theta_c = \frac{y}{f_c} \implies \theta_c = \arctan\left(\frac{4.16~\text{mm}}{100~\text{mm}}\right) = \pm 2.17^\circ\]

Because CL ($f_c = 100~\text{mm}$) and the illumination tube lens $\text{TL}_1$ ($f_t = 100~\text{mm}$) form a $1:1$ $4f$ relay, the ELD plane is conjugated directly to the back focal plane (BFP) of the illumination objective $\text{MO}_1$,
\begin{itemize}
    \item native tube lens $f_{\text{native}} = 180~\text{mm}$
    \item effective focal length $f_{\text{obj}} = f_{\text{native}}/10 = 18~\text{mm}$
   
\item relay demagnification $M = f_t / f_{\text{obj}} = 5.56\times$.
\end{itemize}
Final angular diversity half-angle $\theta_s$ realized at the sample plane in air
\[\theta_s = \theta_c \ast M\]
\[\theta_{s,\text{air}} = \pm 2.38 \ast 5.56 = \pm13.24^\circ \]
Applying Snell's law at the air-agarose interface ($n = 1.333$), the actual sample-plane illumination half-angle inside the agarose sample is
\[
\theta_{s,\text{agarose}} = \arcsin\left(\frac{\sin(\theta_{s,\text{air}})}{n}\right) = \arcsin\left(\frac{\sin(13.24)}{1.33}\right) = \pm 9.92^\circ,
\]
corresponding to a full angular diversity of $19.83^\circ$.
Final angular diversity at the sample in air and agarose as a function of offset (y) are as follows:
\begin{equation}
    \theta_{s,air}= \sin(\arctan(\frac{y}{f_c})*M
\end{equation}
\begin{equation}
    \theta_{s,\text{agarose}} = \arcsin\left(\frac{\sin(\theta_{s,\text{air}})}{n}\right)
\end{equation}

\subsection{ELD-ELD configuration and maximum NA Limit of MO{\textsubscript{1}}}
The back-pupil radius of $\text{MO}_1$ ($\text{NA} = 0.25$, $f_{\text{obj}} = 18~\text{mm}$) is the maximum offset ($y= Y_{max}$) we can provide.  
\begin{equation}
    R_{\text{BFP}} = f_{\text{obj}} \cdot \text{NA}= Y_{max}
\end{equation}

 \[Y_{max}= 0.25*18=4.50~\text{mm}\]
This back-pupil radius limits the maximum illumination half-angle $\theta_s=
\arcsin(0.25) = \pm 14.48^\circ$ in air and $\arcsin(0.25/1.333) = \pm 10.81^\circ$  inside agarose. In the grating-ELD configuration, $y_{\text{BFP}} = \pm 4.16~\text{mm} < R_{\text{BFP}}$ ($\text{NA}_{\text{used}} = 0.231$), utilizing $92.4\%$ the available illumination NA without pupil clipping.

In the double-ELD configuration (Fig.~S3), the two ELDs are separated by a distance of $15 ~\text{mm}$(minimum possible because of the dual rotating mount, DLM1, Thorlabs). The first ELD projects a continuous ray fan across the second ELD, generating a continuous distribution of usable offsets $y \in [-\text{Y}_{\max}, +\text{Y}_{\max}]~\text{mm}$ at the BFP of $\text{MO}_1$. Continuous angular spectrum with angular spread of $\theta_{s,air}= \pm14.48^\circ$ in air and $\theta_{s,air}= \pm10.81^\circ$ inside agarose utilizing $100\%$ of the available illumination NA.

\subsection{Comparison with Analytical Shadow-Length Model}
Using the full-angle geometric shadow model derived in note~1,

\[L_n = \frac{L_s}{r} = \frac{1 - \sin(\theta_s/2)}{\sin(\theta_s/2)}\]

The realized illumination full angle in agarose $\theta_{s,\text{agarose}} = 19.83^\circ$ ($\theta_s/2 = 9.81^\circ$) in the grating-ELD configuration predicts a normalized shadow length of $L_n = 4.86$. Similarly for the ELD-ELD configuration, $L_n = 4.37$. Table~\ref{tab:angular_diversity} summarizes the calculated and experimentally measured parameters in all three illumination configurations.

\begin{table}[htbp]
\centering
\caption{Summary of achieved angular diversity, numerical-aperture (NA) usage, and comparisons between predicted and experimentally measured normalized shadow lengths ($L_n = L_s/r$) across all three LSFM illumination configurations}
\label{tab:angular_diversity}
\small
\begin{tabular}{lccccccc}

\toprule
Configuration & Element & BFP Offset & $\theta_{s,\text{air}}$ & $\theta_{s,\text{agarose}}$ &  Predicted & Exp. Measured \\
 & Spacing & $y$ (mm) & Full (Half) & Full (Half)  & $L_n$ & $L_n$\\
\midrule
Single-ELD & - & $0$ & $0^\circ$ ($\pm 0^\circ$) & $0^\circ$ ($\pm 0^\circ$)  & $\infty$ & $\infty$  \\
Grating + ELD & $220~\text{mm}$ & $\pm 3.78$ & $26.48^\circ$ ($\pm 13.24^\circ$) & $19.83^\circ$ ($\pm 9.81^\circ$)  & $4.86$ & $4.87$\\
Double-ELD & $15~\text{mm}$ & $\pm4.5$ & $28.64^\circ$ ($\pm14.32^\circ$) & $21.44^\circ$ ($\pm10.81^\circ$)  & $4.37$ &$4.39$ \\
\bottomrule
\end{tabular}
\end{table}

\newpage

\section{Light-Sheet Waist, Rayleigh Range, Axial Resolution, and Usable FOV}
\label{sec:sheet_thickness}
To evaluate the spatial confinement and optical sectioning performance of all three engineered line diffuser (ELD) configurations (Single-ELD, Grating-ELD, and Double-ELD), we characterized the light-sheet waist ($w_0$) and waist thickness variation along the propagation axis (Rayleigh range,$\Delta x$). Light-sheet waist thickness helps characterize axial resolution of the system; a smaller waist provides fine axial resolution. Rayleigh range is defined as the propagation distance over which sheet thickness remains within $\sqrt{2}\,w_0$, and the usable FOV of the light-sheet system is twice the Rayleigh range $x$ ($FOV_{usable} = 2\Delta x$).

 We perform direct imaging of the cross-sectional beam profile of light-sheet on the camera sensor while translating the sensor along the illumination propagation axis across the working distance ($x = 0$) of $\text{MO}_1$ to record the full-width at half-maximum (FWHM) sheet thickness $w(x)$ for all three configurations.

 \begin{figure}[htbp]
     \centering
     \includegraphics[width=\linewidth]{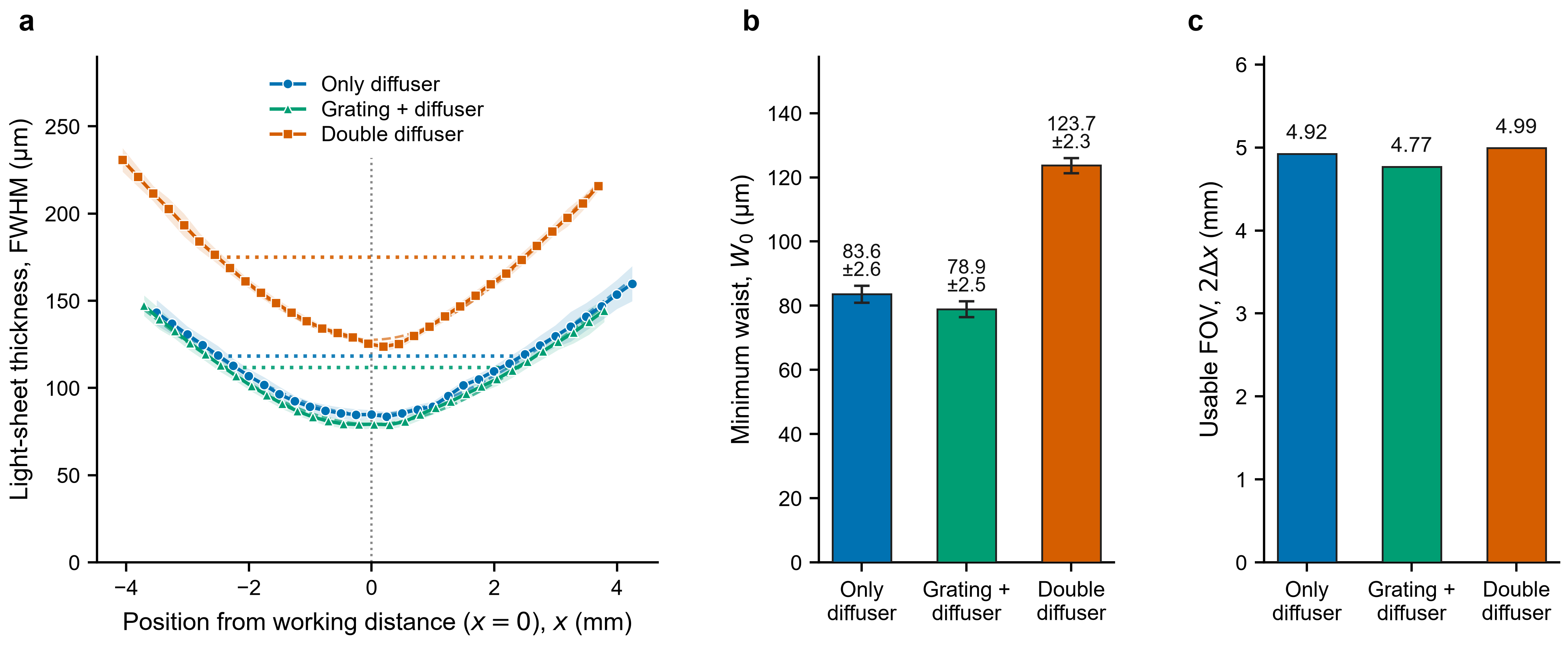}
     \caption{(a) Light-sheet thickness along propagation axis (x), (b) minimum waist of light-sheet at working distance (x=0), and (c) usable field of view using all three configurations}
     \label{fig:placeholder}
 \end{figure}
\begin{table}[htbp]
\centering
\caption{Measured light-sheet waist thickness ($w_0$, FWHM), Rayleigh range ($\Delta x$for), and usable FOV ($2\Delta x$  across all three illumination configurations).}
\label{tab:sheet_thickness}

\begin{tabular}{lccc}
\toprule
Illumination Configuration & Waist Thickness $w_0$ & Rayleigh range  &  Usable FOV \\
 & (FWHM, $\mu\text{m}$) & ($\Delta x$ where $w \le \sqrt{2}w_0$, mm) & ($2\Delta x$, mm) \\
\midrule
Single-ELD & $83.6\pm 2.6$ & $2.46$ & $4.92$ \\
Grating + ELD  & $78\pm2.5$ & $2.38$ & $4.76$ \\
Double-ELD & $123.7\pm2.3$ & $2.50$ & $5.00$ \\
\bottomrule
\end{tabular}
\end{table}

The depth of field (DOF) of the detection objective is defined by 
\begin{equation}
    DOF = \frac{2*n*\lambda}{NA^2}
\end{equation}
\[DOF_{air} = \frac{2*510 nm}{0.1^2}= 102 \mu m\]
\[DOF_{agarose} = \frac{2*1.33*510 nm}{0.1^2}= 135 \mu m\]

The light-sheet waist should be less than the DOF for fine optical sectioning. As shown in Table \ref{tab:sheet_thickness}, for all configurations, the light-sheet waist is less than DOF except for the double ELD, where the beam waist is slightly thicker than the DOF in air but still less than the DOF in agarose. All configuration light-sheet provides an extended, uniform propagation zone across the entire multi-millimeter FOV without requiring axial waist sweeping, while confining excitation to a $\sim 0.1~\text{mm}$ optical slice to reject out-of-focus background fluorescence. Because angular diversity is generated along the lateral ($y$) axis whereas sheet thickness is determined independently along the orthogonal ($z$) axis, thinner light-sheets for high-NA cellular LSFM can be achieved directly by substituting a tighter divergence ELD (e.g., $\theta_{\perp} = 0.1^\circ\text{--}0.2^\circ$) or increasing the illumination relay demagnification $M$.

\begin{figure}[htbp]
\vspace{25pt}
\centering
\fbox{\includegraphics[width=0.98\linewidth]{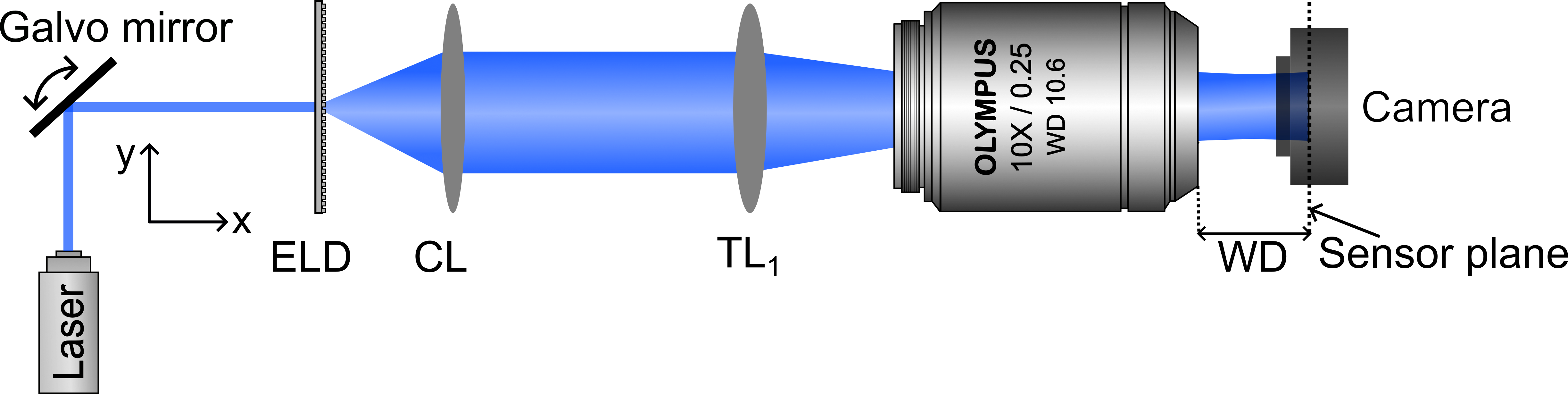}}
\caption{Schematic diagram of the experimental setup for capturing light-sheet cross-sections to do the speckle analysis. To capture the light-sheet at its thinnest waist, we have placed the camera sensor at the working distance (WD) of the microscope objective. }
\label{figs3}
\end{figure}

\begin{figure}[htbp]
\vspace{30pt}
\centering
{\includegraphics[width=.9\linewidth]{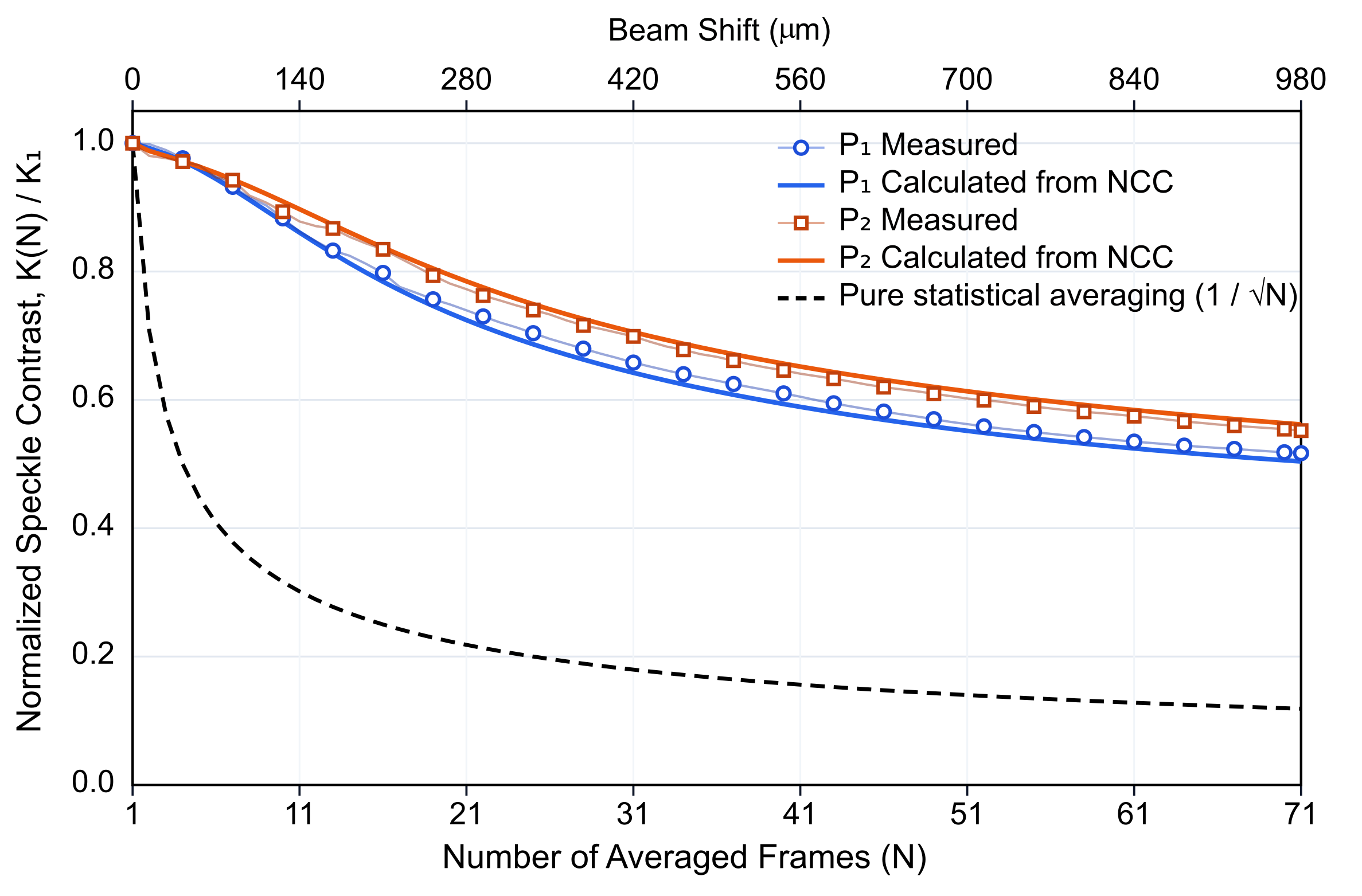}}
\caption{Normalized speckle contrast decay $K(N)/K_1$ as a function of the number of averaged frames $N$ ($1\text{–}71$, bottom axis) and total lateral beam displacement on the ELD ($0\text{–}980\text{ }\mu\text{m}$ in $14\text{ }\mu\text{m}$ steps, top axis). Experimental measurements closely match the partially correlated contrast predicted directly from the measured NCC curves (solid lines). When speckle patterns are 100\% statistically independent (pure statistical averaging), the contrast decreases according to the well-known mathematical law $K(N)= 1/\sqrt{N}$, as shown in the figure with the black dotted line. After longer beam shift, N becomes high and the contrast get  stabilized because of statistical averaging. }
\label{figs4}
\end{figure}

\begin{table}[htbp]
\vspace{25pt}
\centering
\caption{Comparison of angular diversity created by grating and galvo scan in the grating + ELD configuration}
\begin{tabular}{lccc}
\hline
Method & Offset & Angular diversity in air & Angular diversity in agarose  \\
& $y (mm)$ & $\theta_{\mathrm{air}} (degree)$ & $\theta_{\mathrm{agarose}} (degree)$ \\
\hline
Grating & $\pm 4.16$ & $\pm 13.24$ & $\pm 9.92$ \\
Scan & $\pm 0.33$ & $\pm 0.54$ & $\pm 0.40$ \\
Angular diversity ratio & & $\sim 25\times$ & $\sim 25\times$ \\
\hline
\end{tabular}
\end{table}

\begin{table}[htbp]
    \centering
    \caption{Measured speckle size ($P_1, P_2$) and corresponding beam diameter on ELD with their respective decrorrelation length ($d_{1/e}$). }
    \label{tab:speckle_parameters}
    \begin{tabular}{lccc}
        \hline
        Speckle & Speckle size (FWHM, $\mu$m) &
        Beam diameter on ELD (FWHM, mm) &
        $d_{1/e}$ ($\mu$m) \\
        \hline
        P1 & 10.5 & 0.80 & 112 \\
        P2 & 8.0  & 1.30 & 154 \\
        \hline
    \end{tabular}
\end{table}

\begin{table}[htbp]
    \centering
    \caption{Laser power measured at the sample with different input laser powers in all three configurations.}
    \label{tab:sample power}
    \begin{tabular}{lccc}
        \hline
        Configurations & & Laser power at sample with input power   \\
         & 0.94 mw & 3.43 mw & 7.00 mw \\
        \hline
        Single-ELD & $31\pm0.74 \mu w$ & $113.7\pm0.74\mu w$ & $231\pm0.73\mu w$ \\
        Grating-ELD & $9\pm0.82\mu w$ & $29\pm0.72\mu w$ & $59.44\pm0.67\mu w$ \\
        ELD-ELD & $3.6\pm0.78\mu w$ & $16.7\pm0.72\mu w$ & $34.1\pm0.77\mu w$ \\
        \hline
    \end{tabular}
\end{table}

\begin{figure}[htbp]
\centering
\fbox{\includegraphics[width=0.98\linewidth]{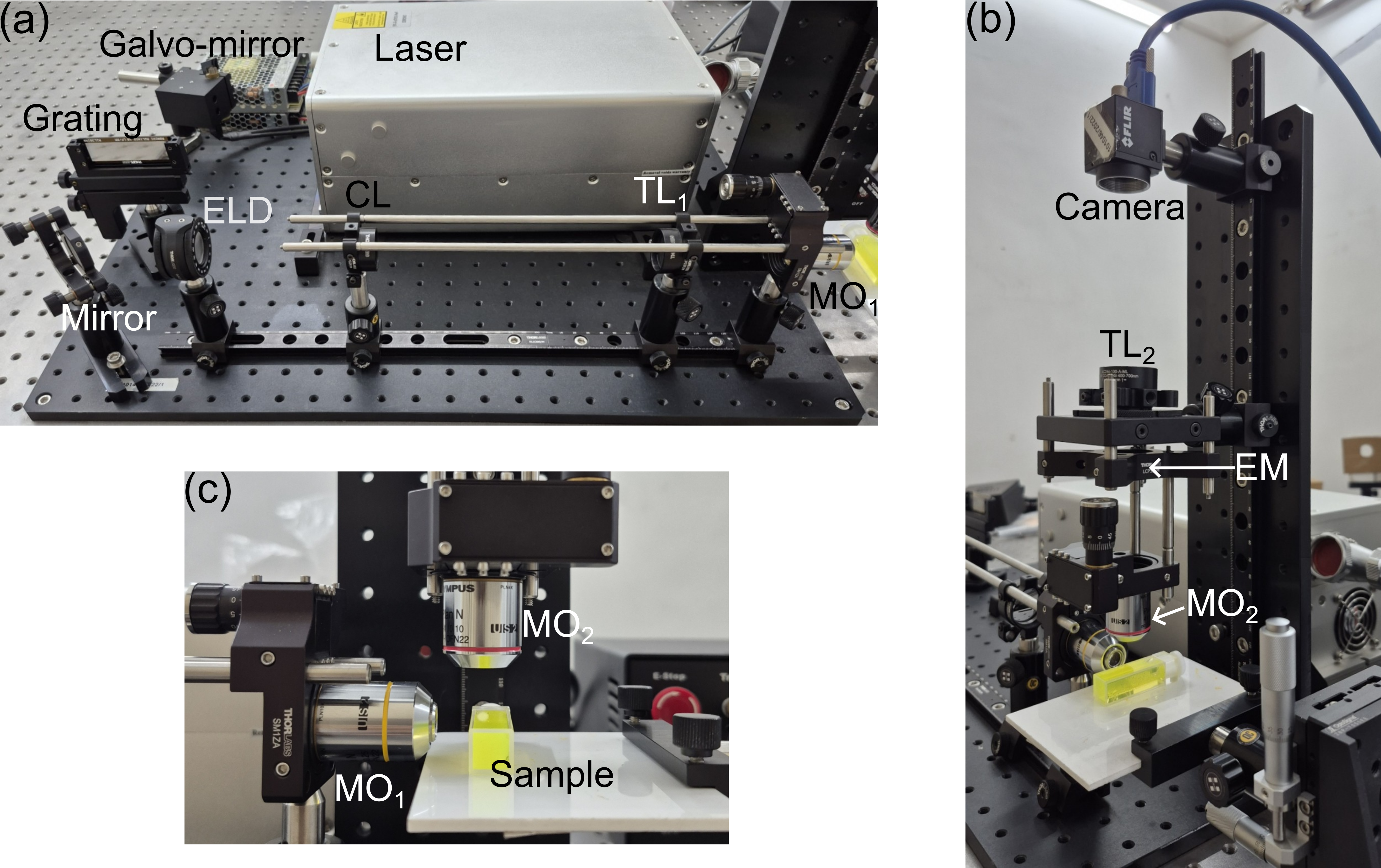}}
\caption{Experimental setup (a) Illumination arm consisting of laser, galvo mirror, grating, mirror, ELD, CL, TL1, and MO1. (b) Detection arm consisting of MO2, emission filter (EM), TL2, and camera sensor. (c) Close-up view of both illumination (MO1) and detection objective (MO2) with sample. CL: collimating lens; TL\textsubscript{1}, TL\textsubscript{2}: tube lens; EM: emission filter; }
\label{figs6}
\end{figure}

\newpage
\printbibliography

@article{kumarTiltinvariantScannedOblique2019,
	title = {Tilt-invariant scanned oblique plane illumination microscopy for large-scale volumetric imaging},
	volume = {44},
	copyright = {© 2019 Optical Society of America},
	issn = {1539-4794},
	url = {https://opg.optica.org/ol/abstract.cfm?uri=ol-44-7-1706},
	doi = {10.1364/OL.44.001706},
	language = {EN},
	number = {7},
	urldate = {2026-09-11},
	journal = {Optics Letters},
	publisher = {Optica Publishing Group},
	author = {Kumar, Manish and Kozorovitskiy, Yevgenia},
	month = apr,
	year = {2019},
	pages = {1706--1709},
}

@article{kumarIntegratedOneTwophoton2018,
	title = {Integrated one- and two-photon scanned oblique plane illumination ({SOPi}) microscopy for rapid volumetric imaging},
	volume = {26},
	copyright = {© 2018 Optical Society of America},
	issn = {1094-4087},
	url = {https://opg.optica.org/oe/abstract.cfm?uri=oe-26-10-13027},
	doi = {10.1364/OE.26.013027},
	language = {EN},
	number = {10},
	urldate = {2026-09-11},
	journal = {Optics Express},
	publisher = {Optica Publishing Group},
	author = {Kumar, Manish and Kishore, Sandeep and Nasenbeny, Jordan and McLean, David L. and Kozorovitskiy, Yevgenia},
	month = may,
	year = {2018},
	pages = {13027--13041},
}

@article{huiskenOpticalSectioningDeep2004,
  title = {Optical {{Sectioning Deep Inside Live Embryos}} by {{Selective Plane Illumination Microscopy}}},
  author = {Huisken, Jan and Swoger, Jim and Del Bene, Filippo and Wittbrodt, Joachim and Stelzer, Ernst H. K.},
  year = 2004,
  month = aug,
  journal = {Science},
  volume = {305},
  number = {5686},
  pages = {1007--1009},
  publisher = {American Association for the Advancement of Science},
  doi = {10.1126/science.1100035},
  urldate = {2025-04-21}
}

@book{goodmanSpecklePhenomenaOptics2007,
	title = {Speckle {Phenomena} in {Optics}: {Theory} and {Applications}},
	isbn = {978-0-9747077-9-2},
	shorttitle = {Speckle {Phenomena} in {Optics}},
	language = {en},
	publisher = {Roberts and Company Publishers},
	author = {Goodman, Joseph W.},
	year = {2007},
}

@article{zhangOpticalSectioningMethods2025,
	title = {Optical sectioning methods in three-dimensional bioimaging},
	volume = {14},
	copyright = {2025 The Author(s)},
	issn = {2047-7538},
	url = {https://www.nature.com/articles/s41377-024-01677-x},
	doi = {10.1038/s41377-024-01677-x},
	language = {en},
	number = {1},
	urldate = {2025-01-09},
	journal = {Light: Science \& Applications},
	publisher = {Nature Publishing Group},
	author = {Zhang, Jing and Qiao, Wei and Jin, Rui and Li, Hongjin and Gong, Hui and Chen, Shih-Chi and Luo, Qingming and Yuan, Jing},
	month = jan,
	year = {2025},
	pages = {11},
}

@article{planchonRapidThreedimensionalIsotropic2011,
  title = {Rapid Three-Dimensional Isotropic Imaging of Living Cells Using {{Bessel}} Beam Plane Illumination},
  author = {Planchon, Thomas A. and Gao, Liang and Milkie, Daniel E. and Davidson, Michael W. and Galbraith, James A. and Galbraith, Catherine G. and Betzig, Eric},
  year = 2011,
  month = may,
  journal = {Nature Methods},
  volume = {8},
  number = {5},
  pages = {417--423},
  publisher = {Nature Publishing Group},
  issn = {1548-7105},
  doi = {10.1038/nmeth.1586},
  urldate = {2025-04-24},
  copyright = {2011 Springer Nature America, Inc.},
  langid = {english}
}

@article{olarteLightsheetMicroscopyTutorial2018,
	title = {Light-sheet microscopy: a tutorial},
	volume = {10},
	issn = {1943-8206},
	shorttitle = {Light-sheet microscopy},
	url = {https://opg.optica.org/abstract.cfm?URI=aop-10-1-111},
	doi = {10.1364/AOP.10.000111},
	language = {en},
	number = {1},
	urldate = {2024-07-26},
	journal = {Advances in Optics and Photonics},
	author = {Olarte, Omar E. and Andilla, Jordi and Gualda, Emilio J. and Loza-Alvarez, Pablo},
	month = mar,
	year = {2018},
	pages = {111},
}

@article{ricciRemovingStripingArtifacts2022,
	series = {The {Resolution} {Revolution}: {Fluorescence} {Microscopy} of {Biological} {Samples} from {Micro} to {Meso}},
	title = {Removing striping artifacts in light-sheet fluorescence microscopy: a review},
	volume = {168},
	issn = {0079-6107},
	shorttitle = {Removing striping artifacts in light-sheet fluorescence microscopy},
	url = {https://www.sciencedirect.com/science/article/pii/S0079610721000821},
	doi = {10.1016/j.pbiomolbio.2021.07.003},
	urldate = {2024-03-14},
	journal = {Progress in Biophysics and Molecular Biology},
	author = {Ricci, Pietro and Gavryusev, Vladislav and Müllenbroich, Caroline and Turrini, Lapo and de Vito, Giuseppe and Silvestri, Ludovico and Sancataldo, Giuseppe and Pavone, Francesco Saverio},
	month = jan,
	year = {2022},
	pages = {52--65},
}

@article{akramLaserSpeckleReduction2010,
  title = {Laser Speckle Reduction Due to Spatial and Angular Diversity Introduced by Fast Scanning Micromirror},
  author = {Akram, M. Nadeem and Tong, Zhaomin and Ouyang, Guangmin and Chen, Xuyuan and Kartashov, Vladimir},
  year = 2010,
  month = jun,
  journal = {Applied Optics, Vol. 49, Issue 17, pp. 3297-3304},
  publisher = {Optica Publishing Group},
  doi = {10.1364/AO.49.003297},
  urldate = {2026-12-11},
  copyright = {\copyright{} 2010 Optical Society of America},
  langid = {english}
}

@article{vettenburgLightsheetMicroscopyUsing2014,
	title = {Light-sheet microscopy using an {Airy} beam},
	volume = {11},
	copyright = {2014 Springer Nature America, Inc.},
	issn = {1548-7105},
	url = {https://www.nature.com/articles/nmeth.2922},
	doi = {10.1038/nmeth.2922},
	language = {en},
	number = {5},
	urldate = {2024-04-15},
	journal = {Nature Methods},
	publisher = {Nature Publishing Group},
	author = {Vettenburg, Tom and Dalgarno, Heather I. C. and Nylk, Jonathan and Coll-Lladó, Clara and Ferrier, David E. K. and Čižmár, Tomáš and Gunn-Moore, Frank J. and Dholakia, Kishan},
	month = may,
	year = {2014},
	pages = {541--544},
}

@article{huiskenEvenFluorescenceExcitation2007,
	title = {Even fluorescence excitation by multidirectional selective plane illumination microscopy ({mSPIM})},
	volume = {32},
	copyright = {https://doi.org/10.1364/OA\_License\_v1\#VOR},
	issn = {0146-9592, 1539-4794},
	url = {https://opg.optica.org/abstract.cfm?URI=ol-32-17-2608},
	doi = {10.1364/OL.32.002608},
	language = {en},
	number = {17},
	urldate = {2025-01-26},
	journal = {Optics Letters},
	author = {Huisken, Jan and Stainier, Didier Y. R.},
	month = sep,
	year = {2007},
	pages = {2608},
}

@article{sancataldoFlexibleMultiBeamLightSheet2019,
	title = {Flexible {Multi}-{Beam} {Light}-{Sheet} {Fluorescence} {Microscope} for {Live} {Imaging} {Without} {Striping} {Artifacts}},
	volume = {13},
	issn = {1662-5129},
	url = {https://www.frontiersin.org/articles/10.3389/fnana.2019.00007/full},
	doi = {10.3389/fnana.2019.00007},
	urldate = {2024-03-13},
	journal = {Frontiers in Neuroanatomy},
	author = {Sancataldo, Giuseppe and Gavryusev, Vladislav and De Vito, Giuseppe and Turrini, Lapo and Locatelli, Massimiliano and Fornetto, Chiara and Tiso, Natascia and Vanzi, Francesco and Silvestri, Ludovico and Pavone, Francesco Saverio},
	month = feb,
	year = {2019},
	pages = {7},
}

@article{taylorDiffuseLightsheetMicroscopy2018a,
	title = {Diffuse light-sheet microscopy for stripe-free calcium imaging of neural populations},
	volume = {11},
	issn = {1864-0648},
	url = {https://onlinelibrary.wiley.com/doi/abs/10.1002/jbio.201800088},
	doi = {10.1002/jbio.201800088},
	language = {en},
	number = {12},
	urldate = {2025-09-09},
	journal = {Journal of Biophotonics},
	author = {Taylor, Michael A. and Vanwalleghem, Gilles C. and Favre-Bulle, Itia A. and Scott, Ethan K.},
	year = {2018},
}

@article{ryuStripeArtifactMitigation2025,
	title = {Stripe artifact mitigation in light sheet fluorescence microscopy with multiple light sheets generated by a micro-lens array},
	volume = {50},
	issn = {0146-9592, 1539-4794},
	url = {https://opg.optica.org/abstract.cfm?URI=ol-50-9-2824},
	doi = {10.1364/OL.549133},
	language = {en},
	number = {9},
	urldate = {2025-09-10},
	journal = {Optics Letters},
	author = {Ryu, Inkeon and Kim, Daekeun},
	month = may,
	year = {2025},
	pages = {2824},
}

@book{daintyLaserSpeckleRelated1975,
	address = {Berlin, Heidelberg},
	series = {Topics in {Applied} {Physics}},
	title = {Laser {Speckle} and {Related} {Phenomena}},
	volume = {9},
	copyright = {http://www.springer.com/tdm},
	isbn = {978-3-662-43207-5 978-3-662-43205-1},
	url = {http://link.springer.com/10.1007/978-3-662-43205-1},
	doi = {10.1007/978-3-662-43205-1},
	urldate = {2026-07-16},
	publisher = {Springer},
	editor = {Dainty, J. C.},
	year = {1975},
}

\end{document}